\documentclass[12pt]{article}

\usepackage[letterpaper,margin=1in]{geometry}
\usepackage{setspace}
\usepackage{microtype}
\usepackage{parskip}
\usepackage{enumitem}
\usepackage{caption}
\usepackage{xcolor}

\setlist{itemsep=0.35em,topsep=0.5em}
\newcommand{\IEEEauthorblockN}[1]{\textbf{#1}\\[0.35em]}
\newcommand{\IEEEauthorblockA}[1]{\begin{minipage}[t]{0.42\textwidth}\centering #1\end{minipage}}
\newenvironment{IEEEkeywords}{\par\vspace{0.75em}\noindent\textbf{Keywords:} }{\par\vspace{0.75em}}

\usepackage{amsmath,amssymb,amsthm}
\usepackage{booktabs}
\usepackage{cite}
\usepackage{tikz, pgfplots}
\usepackage{url}
\usepackage{balance}
\usepackage{comment}
\usetikzlibrary{arrows.meta,positioning, calc}

\newtheorem{theorem}{Theorem}

\newtheorem{corollary}{Corollary}
\newtheorem{definition}{Definition}

\DeclareMathOperator{\Path}{Path}
\DeclareMathOperator{\lat}{lat}

\begin{document}

\title{Frontier Evaluation for Delay-Aware Two-Link Reinforcement of Tree Networks}

\author{
\IEEEauthorblockN{Ahaan Pathak}
\IEEEauthorblockA{
Robbinsville High School\\
Robbinsville, New Jersey, USA\\
pathak.ahaan1@gmail.com
}
\and
\IEEEauthorblockN{Adi Bawiskar}
\IEEEauthorblockA{
Naperville North High School\\
Naperville, Illinois, USA\\
aabawiskar@gmail.com
}
}

\maketitle

\begin{abstract}
Tree-shaped communication networks are inexpensive to deploy but vulnerable:
the failure of one original cable can disconnect an entire downstream subtree
from its root. We study a restricted reinforcement problem in which at most two
backup links may be added to a rooted tree whose devices have nonnegative
criticality weights. When a failed edge is covered by a backup link, affected
devices can reconnect through a detour, although the detour may increase
communication latency. We therefore measure service loss using both weighted
disconnection penalties and weighted additional rerouting latency. For any
fixed pair of backup links, we show that the worst covered failure can be
identified by evaluating at most ten representative tree edges. To obtain this
bound, we partition the two protected paths into at most five regions whose
edges are covered by the same links, split each region into at most two
root-directed branches, and prove that failure loss cannot decrease toward the
root within a branch.
Across $868,893$ validation comparisons, frontier and exhaustive evaluation
agreed exactly. On networks with $n=400$ vertices, frontier evaluation reduced full failure
evaluations by $98.7\%$ and achieved an aggregate runtime speedup of
approximately $19.6\times$.
\end{abstract}


\section{Introduction}
Many low-cost sensor and control networks are deployed as trees: each device
has a unique route to a gateway, server, or controller. Trees minimize the
number of installed cables, but every edge is a bridge. Consequently, a single
failure may disconnect a large downstream region. Complete protection can be
obtained by adding enough links to make the network two-edge-connected, which
is the classic Tree Augmentation Problem (TAP) \cite{grandoni2018,kortsarz2018,nutov2021}.
In practice, only a small number of backup links may be installed because of
physical or operational constraints.

We study a deliberately restricted engineering question:

\emph{Given a rooted, weighted tree and a set of permissible candidate links, which set of at most two backup links minimizes the worst service loss caused by any single tree edge failure?}

Unlike a connectivity-only objective, our model recognizes that a restored route may still be substantially slower than the original route. Service loss therefore includes both complete disconnection and additional latency caused by rerouting. This paper presents four primary contributions:
\begin{enumerate}
    \item a delay-aware service-loss model for at most two backup links
    \item a decomposition of two protected paths into consistently covered regions and monotone branches
    \item a proof that failure loss cannot decrease as the failed edge moves toward the root within a branch
    \item a frontier-based exact evaluator for fixed backup link sets. 
\end{enumerate}
The evaluator works by grouping adjacent protected edges whenever the same
backup links cover them. Each resulting region is split at its point closest to
the root, producing ancestor--descendant branches. Along each branch, moving a
failure rootward preserves the penalties of vertices already downstream and
can only add new, nonnegative penalties. The branch maximum must therefore
occur at its topmost edge, so the evaluator need not score every covered edge.
\section{Related Work}
The Tree Augmentation Problem (TAP) asks for a minimum set of additional links whose addition makes a tree two-edge-connected. A link joining vertices $u$ and $v$ covers the tree edges on the unique $u$--$v$ path. TAP and its weighted variants have motivated extensive work on approximation algorithms and survivable network design \cite{grandoni2018,kortsarz2018,nutov2021}.

A related line of work studies routing after network failures. Bhosle and Gonzalez consider single-link failure recovery in shortest-path trees and compute replacement paths after individual tree-edge failures \cite{bhosle2004}. Parter and Peleg study sparse fault-tolerant BFS structures that preserve shortest-path connectivity following a single edge or vertex failure \cite{parter2016}. These problems seek recovery routes or fault-tolerant subgraphs in a given network, rather than selecting a fixed set of at most two candidate backup links. 

Backup-link augmentation has also been studied specifically for tree-structured communication networks. Kamto et al.\ augment rooted tree networks with backup links to improve connectivity under failures in Advanced Metering Infrastructure \cite{kamto2016}. Other backup-routing work explicitly incorporates delay-related requirements. For example, Huang and Zhang impose hop constraints on backup paths to control reliability and delay in industrial networks \cite{huang2024}.

Our objective is intentionally narrower in a different direction: at most two
candidate links are selected, uncovered edges are allowed, and service loss
includes rerouting delay. Rather than requiring complete protection, we minimize the maximum
delay-aware service loss that remains.

\section{Model}
Let $T=(V,E)$ be a tree rooted at $r$. Each vertex $v$ has nonnegative criticality weight $w(v)\geq 0$. Each tree-edge $e$ has a natural latency $\chi(e)$. For an edge $e$, deletion of $e$ separates $T$ into two components. Let $C_e$ denote the downstream component not containing $r$.

Let $\mathcal{L}$ be the set of permissible non-tree links. Physical,
geometric, or operational restrictions are incorporated by including only
feasible candidate links in $\mathcal{L}$.

For a backup link $\lambda\in\mathcal{L}$ between vertices $a$ and $b$, let
$\Path(\lambda)$ denote the unique path between $a$ and $b$ in the original
tree (we also denote this path by $\Path(a, b)$). As in \cite{kortsarz2018}, we say that $\lambda$ covers a tree edge $e$ when
\[
e\in\Path(\lambda) .
\]

Let $F$ be a set of at most $2$ backup links: $F \subseteq \mathcal{L}$, $|F| \leq 2$. When an edge $e \in E$ fails, and $e$ is covered by a backup link, any vertex $x \in C_e$ must reroute its traffic to the root $r$ using the installed backup links in $F$. We assume that a rerouted path uses at most one backup link. Tree edge
and backup link latencies are constant, and congestion, capacity, or other constraints
are not modeled.

\subsection{Coverage and Rerouted Latency}

For a failed edge $e$, define the active backup link set
\begin{equation}
\mathcal{A}_e
=
\{\lambda\in F:e\in \Path(\lambda)\} \subseteq F.
\label{eq:active-links}
\end{equation}

Equivalently, $\mathcal{A}_e$ contains the backup links that cover $e$. For $\lambda\in\mathcal{A}_e$, let $a_e(\lambda)$ denote its endpoint in
$C_e$, and let $b_e(\lambda)$ denote its endpoint outside $C_e$. For
$x\in C_e$, the latency notation used below is summarized here.

\begin{center}
\small
\begin{tabular}{@{}lp{0.68\textwidth}@{}}
\toprule
Notation & Meaning \\
\midrule
$\chi(e)$ & latency of tree edge $e$ \\
$\psi(\lambda)$ & latency of backup link $\lambda$ \\
$\lat(a,b)$ & total latency along the unique tree path from $a$ to $b$ \\
$L_e(x,\lambda)$ & rerouted latency from $x$ to $r$ through a particular backup link $\lambda$ after $e$ fails \\
$\ell_e(x\mid F)$ & fastest rerouted latency available to $x$ among the installed links that cover $e$ \\
\bottomrule
\end{tabular}
\end{center}

For vertices $a$ and $b$, tree-path latency is
\[
\lat(a,b)=\sum_{f\in\Path(a,b)}\chi(f).
\]
The rerouted journey has three parts: travel to the downstream backup
endpoint, cross the backup link, and travel from its other endpoint to the
root. Thus, the latency of the route through $\lambda$ is
\begin{equation}
L_e(x,\lambda)
=
\lat\left(x,a_e(\lambda)\right)
+
\psi(\lambda)
+
\lat\left(b_e(\lambda),r\right).
\label{eq:single-link-latency}
\end{equation}

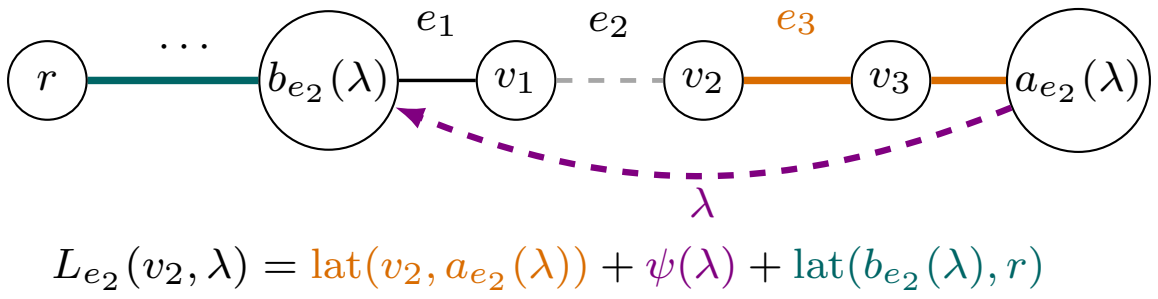
\begin{figure}[t]
\centering
\begin{tikzpicture}[
  scale=0.62,
  every node/.style={circle,draw,minimum size=5.2mm,inner sep=0.6pt,font=\scriptsize},
  treeedge/.style={line width=0.65pt},
  brokenedge/.style={line width=0.9pt,dashed,gray!70,
    decoration={segment length=1.6mm,amplitude=0.5mm},decorate},
  seg1/.style={line width=1.4pt,orange!85!black},   
  seg3/.style={line width=1.4pt,teal!80!black},     
  linkstyle/.style={violet,dashed,line width=1.2pt,-{Latex[length=2mm]}} 
]

\node (r)   at (0,0)   {$r$};
\node (b)   at (3.0,0) {$b_{e_2}(\lambda)$};
\node (v1)  at (5,0) {$v_1$};
\node (v2)  at (7,0) {$v_2$};
\node (v3)  at (9,0) {$v_3$};
\node (a)   at (11,0) {$a_{e_2}(\lambda)$};

\draw[treeedge,dotted] (r) -- (b);
\node[draw=none,rectangle,font=\scriptsize] at (1.5,0.35) {$\cdots$};

\draw[treeedge] (b) -- node[draw=none,rectangle,font=\scriptsize,above=1mm]{$e_1$} (v1);

\draw[brokenedge] (v1) -- (v2);
\node[draw=none,rectangle,font=\scriptsize,above=1mm] at (6,0) {$e_2$};

\draw[seg1] (v2) -- node[draw=none,rectangle,font=\scriptsize,above=1mm]{$e_3$} (v3);

\draw[seg1] (v3) -- (a);

\draw[linkstyle] (a) to[bend left=22] node[anchor=north, draw=none,rectangle,fill=none,font=\scriptsize,pos=0.5,yshift=1mm]{$\lambda$} (b);

\draw[seg3] (b) -- (r);

\node[draw=none,rectangle,align=left,anchor=west,font=\scriptsize] at (0,-2)
{$L_{e_2}(v_2,\lambda) =
 \textcolor{orange!85!black}{\lat(v_2,a_{e_2}(\lambda))}
 + \textcolor{violet}{\psi(\lambda)}
 + \textcolor{teal!80!black}{\lat(b_{e_2}(\lambda),r)}$};
\end{tikzpicture}
\caption{Rerouted latency $L_{e_2}(v_2,\lambda)$ after failure of edge $e_2$
(between $v_1$ and $v_2$, drawn broken). Vertex $v_2\in C_{e_2}$ reaches
$a_{e_2}(\lambda)$ via the surviving downstream edges
(\textcolor{orange!85!black}{orange}), crosses the backup link $\lambda$
(\textcolor{violet}{violet}), then reaches $r$ along the
path through $b_{e_2}(\lambda)$ (\textcolor{teal!80!black}{teal}).}
\label{fig:latency-detour}
\end{figure}

If several backup links cover $e$, the vertex uses the fastest available
one-link detour:
\begin{equation}
\ell_e(x\mid F)
=
\min_{\lambda\in\mathcal{A}_e}
L_e(x,\lambda).
\label{eq:rerouted-latency}
\end{equation}

The normal pre-failure latency of vertex $v$ is naturally given by $\lat(v, r)$.

\subsection{Loss Equation}
The loss from failure of edge $e$ is the sum of the penalties incurred by
vertices in its downstream component. If no link in $F$ covers $e$, a vertex
$x\in C_e$ is isolated from $r$ and incurs penalty $\kappa w(x)$, where
$\kappa$ is a disconnection penalty measured in units of latency. If at least
one installed link covers $e$, the vertex remains connected and incurs
$w(x)\mathcal{M}(x,e,F)$, where
\begin{equation}
    \mathcal{M}(x, e, F) = \max(0, \ell_e(x \mid F)-\lat(x,r))
\end{equation}
This quantity measures additional latency; it is zero when rerouting is no
slower than the original route.

Formally, the failure loss with respect to $F$ is
\begin{equation}
    \operatorname{Loss}(e\mid F)
=
\sum_{x\in C_e} g(x\mid e, F)
\end{equation}

\noindent where the individual loss $g(x \mid e, F)$ for a vertex $x$ is
\begin{equation}
g(x\mid e,F)=
\begin{cases}
\kappa w(x), & \mathcal{A}_e=\varnothing,\\
w(x)\mathcal{M}(x,e,F), & \mathcal{A}_e\neq\varnothing.
\end{cases}
\label{eq:individual-loss}
\end{equation}
The design objective is to seek the optimal subset of at most two candidate backup links $F^\star \subseteq \mathcal{L}$ that minimizes the worst-case service loss $\mathcal{X}(F^\star) $ across all single tree edge failures where $\mathcal{X}(F) = \max_{e\in E}\text{Loss}(e \mid F)$.

\section{Structural Results}
The frontier evaluator follows three structural steps. First, we partition the
edges protected by the installed links into maximal segments having identical
coverage. Next, we split each segment at its vertex closest to the root, which
produces at most two ancestor--descendant branches. Finally, we evaluate only
the topmost, or frontier, edge of each branch. The results below establish that
this reduced set still contains a worst covered failure.

\begin{theorem}[Path Intersection Theorem]
Let $P_1$, $P_2$ be two simple paths in a tree $T$. Then $P_1 \cap P_2$ is empty, a single vertex, or a simple path.
\end{theorem}

\begin{proof}
Assume for the sake of contradiction that $P_1 \cap P_2$ is nonempty and disconnected, containing disjoint connected components $Q_1$ and $Q_2$. Consider vertices $a \in Q_1$, $b \in Q_2$. As $a$, $b \in P_1$, and $P_1$ is a simple path in $T$, then there exists a unique subpath $\phi_1 \subseteq P_1$ from $a$ to $b$ by path-uniqueness in trees. Similarly, as $a$, $b \in P_2$, there exists a unique subpath $\phi_2 \subseteq P_2$ from $a$ to $b$. 

By path-uniqueness in trees, $\phi_1 = \phi_2$, thus the unique $a-b$ path lies entirely in $P_1 \cap P_2$, contradicting that they are distinct connected components. Therefore $P_1 \cap P_2$ must be a single simple path.
\end{proof}

\begin{definition}[Consistently-Covered Segments]
    A consistently-covered segment is a maximal contiguous set of tree edges such that every edge is covered by exactly the same nonempty subset of installed backup links.
\end{definition}

\begin{theorem}[Segmentation of Path Unions]
    Let $l_1$ and $l_2$ be two links. Consider their paths $\text{Path}(l_1)$, $\text{Path}(l_2)$. Then the union of paths $\text{Path}(l_1) \cup \text{Path}(l_2)$ is partitioned into at most $5$ contiguous consistently-covered segments.
\end{theorem}

\begin{figure}[h]
\centering
\begin{tikzpicture}[scale = 0.4,
  every node/.style={font=\scriptsize},
  onlyone/.style={line width=1.6pt,blue},
  onlytwo/.style={line width=1.6pt,teal},
  both/.style={line width=1.6pt,magenta}
]

\draw[onlyone] (0,0) -- (0,-2) -- (2,-4);
\draw[both]    (2,-4) -- (2,-6);
\draw[onlyone] (2,-6) -- (0,-8) -- (0,-10);

\draw[onlytwo] (4,0) -- (4,-2) -- (2,-4);
\draw[onlytwo] (2,-6) -- (4,-8) -- (4,-10);

\filldraw[blue]   (0,0)   circle (2pt) node[above]{$p_1$};
\filldraw[teal]   (4,0)   circle (2pt) node[above]{$p_2$};
\filldraw[blue]   (0,-10) circle (2pt) node[below]{$q_1$};
\filldraw[teal]   (4,-10) circle (2pt) node[below]{$q_2$};
\filldraw[magenta](2,-4)  circle (2pt);
\filldraw[magenta](2,-6)  circle (2pt);

\node[blue,align=center]   at (-2.5,-1)  {$S_1$ \\ $\text{Path}(l_1)\setminus P$};
\node[teal,align=center]   at (6.5,-1)   {$S_3$\\ $\text{Path}(l_2)\setminus P$};
\node[magenta,anchor=west, align=center] at (3.3,-5) {$S_5$ \\ $P = \text{Path}(l_1)\cap\text{Path}(l_2)$};
\node[blue,align=center]   at (-2.5,-9)  {$S_2$ \\ $\text{Path}(l_1)\setminus P$};
\node[teal,align=center]   at (6.5,-9)   {$S_4$ \\ $\text{Path}(l_2)\setminus P$};

\draw[gray!50,dashed] (-1.0,-1) -- (0,-1);
\draw[gray!50,dashed] (5.0,-1)  -- (4,-1);
\draw[gray!50,dashed] (2.6,-5)  -- (2,-5);
\draw[gray!50,dashed] (-1.0,-9) -- (0,-9);
\draw[gray!50,dashed] (5.0,-9)  -- (4,-9);

\end{tikzpicture}
\caption{As an example, two backup links $l_1=(p_1,q_1)$ and $l_2=(p_2,q_2)$ produce five
consistently-covered segments labeled $S_1$ through $S_5$ on $\text{Path}(l_1)\cup\text{Path}(l_2)$: two tails of
$\text{Path}(l_1)$ (\textcolor{blue}{blue}), two tails of $\text{Path}(l_2)$
(\textcolor{teal}{teal}), and the shared intersection path $P$
(\textcolor{magenta}{magenta}), each consistently covered by the same subset
of $\{l_1,l_2\}$, as in the proof of Theorem 2. Different backup links and their corresponding paths may produce fewer consistently-covered segments.}
\label{fig:segmentation}
\end{figure}
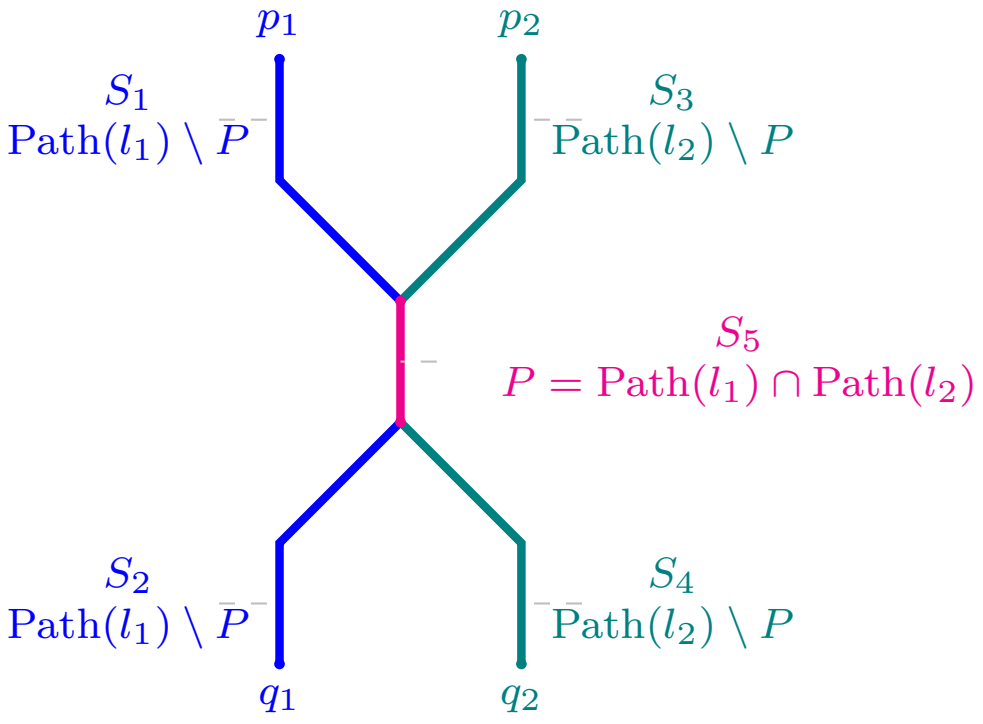

\begin{proof}
    Let $P=\Path(l_1)\cap\Path(l_2)$. By Theorem~1, $P$ is empty, a
    single vertex, or a simple path. If $P$ is empty, the two protected paths
    form two consistently-covered segments. If $P$ is a single vertex, no
    edge is covered by both links, and each entire protected path is a
    consistently-covered segment. Thus both special cases yield at most two
    segments.

    It remains to consider the case in which $P$ contains at least one edge.
\begin{itemize}
    \item Removing $P$ from $\Path(l_1)$ leaves at most two contiguous
    tails, each covered only by $l_1$.
    \item Removing $P$ from $\Path(l_2)$ likewise leaves at most two
    contiguous tails, each covered only by $l_2$.
    \item The edges of $P$ form one segment covered by both $l_1$ and $l_2$.
\end{itemize}
Therefore the union contains at most five consistently-covered segments.
Figure~\ref{fig:segmentation} illustrates the five-segment case.
\end{proof}

\begin{definition}[Apex]
    Define the apex of a path connecting vertices $a$ and $b$ to be the Least Common Ancestor of $a$ and $b$, given by the function $\operatorname{LCA}(a, b) \in V$. Graphically, $\operatorname{LCA}(a, b)$ returns the vertex on the path closest to $r$.
\end{definition}

\begin{definition}[Monotone Branch]
    Let $S$ be a consistently-covered segment. Splitting $S$ at its apex produces at most two ancestor-descendant sub paths, each having the apex as one endpoint. We call each such sub path a monotone branch.
\end{definition}

\begin{figure}[h]
\centering
\begin{tikzpicture}[scale = 0.5,
  every node/.style={font=\scriptsize},
  branchA/.style={line width=1.8pt,orange!85!black},
  branchB/.style={line width=1.8pt,violet},
  apexmark/.style={fill=black,draw=none,circle,minimum size=2.2mm,inner sep=0pt}
]

\draw[branchA] (0,-4) -- (0,-2) -- (1.5,0);
\draw[branchB] (1.5,0) -- (3,-2) -- (3,-4);

\draw[branchA,line width=3.2pt] (0,-2) -- (1.5,0);
\draw[branchB,line width=3.2pt] (1.5,0) -- (3,-2);
\node[orange!85!black,align=center] at (-0.25,-0.65) {frontier edge\\$f_1$};
\node[violet,align=center] at (3.25,-0.65) {frontier edge\\$f_2$};

\filldraw[apexmark, red!80!white] (1.5,0) circle (3pt);
\node[align=center] at (1.5,0.6) {\textcolor{red}{apex of $S$}};

\draw[-{Latex[length=2.5mm]},line width=0.8pt] (1.5,1.0) -- (1.5,2.2);
\node[anchor=west] at (1.65,1.6) {toward root $r$};

\node[orange!85!black,align=center] at (-2.0,-2) {monotone branch \\$B_1$};

\node[violet,align=center] at (5.2,-2) {monotone branch \\$B_2$};

\end{tikzpicture}
\caption{A consistently-covered segment $S$ split at its apex into monotone
branches $B_1$ and $B_2$. The thick topmost edges $f_1$ and $f_2$ are the
frontier edges. Loss cannot decrease in the indicated rootward direction, so
these edges represent the branch maxima used by the evaluator.}
\label{fig:kink-branches}
\end{figure}
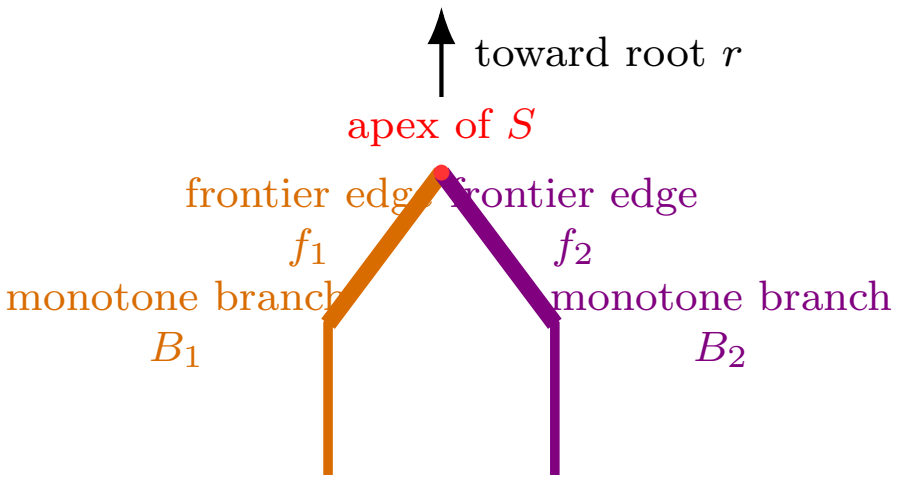

The next two results formalize the key idea. Within a consistently-covered
branch, moving the failed edge toward the root leaves the penalties of
previously affected vertices unchanged and may add more affected vertices.
Since all penalties are nonnegative, total loss cannot decrease.

\begin{theorem}[Individual Loss Invariance on Branches]
    Let $S$ be a consistently-covered segment consisting of at least $2$ edges. Consider edges $e_1$, $e_2 \in S$ such that $e_1$ is an ancestor of $e_2$. Then for any vertex $x \in C_{e_2}$, $g(x \mid e_1, F) = g(x \mid e_2, F)$.
\end{theorem}

\begin{proof}
    As $e_1$ is an ancestor of $e_2$ on a simple path, then $C_{e_2} \subset C_{e_1}$, so for any $x \in C_{e_2}$, $x \in C_{e_1}$. By Definition $1$, $S$ is covered by the same set of backup links, so $\mathcal{A}_{e_1} = \mathcal{A}_{e_2}$. Consider $\lambda \in \mathcal{A}_{e_1}$. Its downstream endpoint under failure of $e_2$, denoted $a_{e_2}(\lambda)$, lies in $C_{e_2}$, and thus lies in $C_{e_1}$ as $C_{e_2} \subset C_{e_1}$. Since exactly one endpoint of $\lambda$ lies in $C_{e_1}$, then $a_{e_2}(\lambda) = a_{e_1}(\lambda)$. 

    Clearly, $b_{e_1}(\lambda) = b_{e_2}(\lambda)$ as $\lambda$ has only $2$ endpoints. Therefore, by $(\ref{eq:single-link-latency})$, $L_{e_1}(x, \lambda) = L_{e_2}(x, \lambda)$. As the active backup link sets $\mathcal{A}_{e_1}$ and $\mathcal{A}_{e_2}$ are equal, then $\ell_{e_1}(x \mid F) = \ell_{e_2}(x \mid F)$ by $(\ref{eq:rerouted-latency})$, and therefore $g(x \! \mid \! e_1, F) = g(x \! \mid \! e_2, F)$.
\end{proof}
\begin{theorem}[Loss Monotonicity]
    Let $F = \{ l_1, l_2\}$ be a set of backup links, with protected paths $\text{Path}(l_1)$, $\text{Path}(l_2)$. Let $S \subseteq \text{Path}(l_1) \cup \text{Path}(l_2)$ be a consistently-covered segment. Within each monotone branch of $S$, $\text{Loss}(e \mid F)$ is monotonically non-decreasing as $e$ moves towards the apex of $S$.
\end{theorem}

\begin{proof}
    Let $S$ be a consistently-covered segment, and let $B \subseteq S$ be a monotone branch. Consider edges $e_1$, $e_2 \in B$, where $e_1$ is an ancestor of $e_2$. Therefore, the downstream component of $e_2$ is a proper subset of the downstream component of $e_1$; $C_{e_2} \subset C_{e_1}$. Then
    \[\text{Loss}(e_1 \mid F) = \sum_{x \in C_{e_1}}g(x \mid e_1, F)\] 
    \[\text{Loss}(e_1 \mid F) = \sum_{x \in C_{e_2}}g(x \mid e_1, F) + \sum_{x \in C_{e_1} \backslash C_{e_2}} g(x \mid e_1, F)\]
    By Theorem $3$, we can perform the substitution:
    \[\text{Loss}(e_1 \mid F) = \sum_{x \in C_{e_2}}g(x \mid e_2, F) + \sum_{x \in C_{e_1} \backslash C_{e_2}} g(x \mid e_1, F)\]
    \[\text{Loss}(e_1 \mid F)= \text{Loss}(e_2 \mid F) + \sum_{x \in C_{e_1} \backslash C_{e_2}} g(x \mid e_1, F)\]
    The individual loss function $g$ is nonnegative for any vertex $x$ by $(\ref{eq:individual-loss})$, and thus
    \[\text{Loss}(e_1 \mid F) \geq \text{Loss}(e_2 \mid F)\]
\end{proof}

\begin{definition}[Frontier Edge]
    Let $F$ be a fixed backup link set. Consider a consistently-covered segment $S$, and a corresponding monotone branch $B \subseteq S$. The edge $e \in B$ that shares a vertex with the apex of $S$ is called a frontier edge. Graphically, frontier edges represent the topmost edges of monotone branches. The set of all such covered frontier edges is denoted by $\mathcal{R}(F)$.
\end{definition}

\begin{corollary}
    The worst-case loss due to an edge failure on a monotone branch occurs when the frontier edge fails due to Theorem $4$. By Theorem $2$ and Definition $3$, $|\mathcal{R}(F)| \leq 5\cdot 2 = 10$. Consequently, the worst-case loss over all covered edges is attained at one of at most $10$ frontier edges.
\end{corollary}

\section{Frontier Evaluation and Exact Optimization}

For a fixed installed backup link set $F$, direct evaluation of
$\mathcal{X}(F)$ considers the failure of every tree edge:
\begin{equation}
    \mathcal{X}(F)
    =
    \max_{e\in E}\operatorname{Loss}(e\mid F).
\end{equation}
We use this exhaustive procedure as a correctness baseline.

The structural results of the previous section allow most covered failures
to be omitted. By Corollary $1$, every covered edge has loss no greater than the frontier edge
above it on the same monotone branch. Thus,
\begin{equation}
\max_{\substack{e\in E\\
\mathcal{A}_e\neq\varnothing}}
\operatorname{Loss}(e\mid F)
=
\max_{e\in\mathcal{R}(F)}
\operatorname{Loss}(e\mid F).
\label{eq:covered-frontier}
\end{equation}

For an uncovered edge $e$, no installed backup link crosses its failure
cut, so its loss is
\begin{equation}
    \operatorname{Loss}(e\mid F)
    =
    \kappa\sum_{x\in C_e} w(x).
\end{equation}
The subtree weights
\[
W_e= \sum_{x\in C_e}w(x)
\]
can therefore be precomputed once for all edges. If either the covered or
uncovered edge set is empty, its corresponding maximum is omitted. Combining the covered and uncovered
cases gives
\begin{equation}
\mathcal{X}(F)
=
\max\left\{
    \max_{e\in\mathcal{R}(F)}
        \operatorname{Loss}(e\mid F),
    \;
    \max_{\substack{e\in E\\
    \mathcal{A}_e=\varnothing}}
        \kappa W_e
\right\}.
\label{eq:frontier-evaluation}
\end{equation}

For two installed backup links, $|\mathcal{R}(F)|\leq 10$ by the structural
results above. Hence only a constant number of covered failures require the
full delay-aware loss calculation for any fixed two-link set.
\subsection{Frontier Evaluator}

For a fixed backup link set $F$, the evaluator proceeds as follows.

\begin{enumerate}
    \item Determine, for every original tree edge, the subset of links in
    $F$ that cover it.

    \item Group adjacent covered edges having the same covering-link subset
    into maximal consistently-covered segments.

    \item For each such segment, identify its vertex closest to the root.
    The one or two segment edges incident to this vertex are the frontier
    edges of its monotone branches.

    \item Compute the full delay-aware failure loss only for these frontier
    edges.

    \item Among uncovered edges, identify the edge of greatest precomputed
    subtree weight and evaluate its disconnection loss.

    \item Return the maximum of the covered-frontier losses and the worst
    uncovered loss.
\end{enumerate}
\subsection{Exact Two-Link Optimization}
The optimizer considers the empty set, every permissible single link, and
every permissible pair. It evaluates each set using the frontier method and
returns one with minimum worst-case loss $\mathcal{X}(F)$. The bound of ten
applies only to the covered edge failures that require full loss evaluation
for a fixed two-link set. Total computation still depends on the network size,
including the work needed to identify coverage and precompute subtree weights,
and on the number $1+|\mathcal{L}|+\binom{|\mathcal{L}|}{2}$ of candidate sets
considered by the optimizer.

\section{Experimental Evaluation}

The experiments address two questions. First, does the implemented frontier
evaluator return exactly the same worst-case loss as direct exhaustive
failure evaluation? Second, how much computation is avoided by restricting
full delay-aware evaluation to frontier failures?

\subsection{Experimental Setup}

We implemented both the exhaustive and frontier evaluators in Python.
Synthetic instances were generated from five tree families: paths, stars,
balanced binary trees, caterpillar trees, and random recursive trees.

Each vertex was assigned a random coordinate in the unit square $[0,1]^2$.
Coordinates were sampled independently and uniformly. For both tree edges and
candidate backup links joining $u$ and $v$, latency was assigned by the same
geometric rule:
\[
\chi(e)=1+10\|p_u-p_v\|_2 \quad (e=\{u,v\}\in E),
\qquad
\psi(\lambda)=1+10\|p_u-p_v\|_2
\quad (\lambda=\{u,v\}\in\mathcal{L}).
\]
Let $R>0$ denote the maximum Euclidean distance allowed between the endpoints
of a candidate backup link. For vertices $u$ and $v$ that were not already
joined by a tree edge, the pair $\{u,v\}$ was included in the candidate-link
set $\mathcal{L}$ when
\[
\|p_u-p_v\|_2 \leq R,
\]
where $p_u$ and $p_v$ denote the coordinates of $u$ and $v$, respectively.
We used $R=0.45$ for the correctness-validation experiments and $R=0.20$
for the larger computational benchmarks. The smaller benchmark radius limits
candidate-set growth on larger instances.

For correctness validation, we considered
$n\in\{8,12,16,20\}$ and four weight models. The root had weight zero.
Every non-root vertex had weight $1$ in the unit model; an independent integer
uniformly distributed on $\{1,\ldots,10\}$ in the uniform model; weight $20$
with probability $0.10$ and weight $1$ otherwise in the sparse
high-criticality model; and
\[
w(v)=\min\{50,\max\{1,\operatorname{round}(3Y)\}\},
\]
where $Y$ was independently sampled from a Pareto distribution with shape
parameter $2$, in the heavy-tailed model. Five independently seeded instances
were generated for every combination of five topologies, four sizes, and four
weight models, giving $5\cdot4\cdot4\cdot5=400$ base instances. Each base
instance was evaluated separately with $\kappa\in\{10,50,100\}$; changing
$\kappa$ changed the disconnection penalty but not the generated tree,
coordinates, latencies, weights, or candidate links.

\subsection{Correctness Validation}

To validate the implementation, we compared frontier evaluation with exhaustive failure evaluation for each tested backup-link set $F$. For every tested $F$, exhaustive evaluation considered every original tree-edge failure. The empty set and all feasible single-link sets were tested; two-link sets were fully enumerated when tractable and otherwise sampled up to 1500 per instance. 

Across 400 generated tree instances and 868,893 fixed-set comparisons, the two evaluators agreed in every case, with maximum observed absolute numerical difference zero. The largest observed covered frontier set contained six edges, compared with the analytical upper bound of ten. Pooling all fixed-set comparisons---equivalently, weighting each instance by its number of tested backup-link sets---gave a mean covered-frontier count of approximately $3.50$. These comparisons validate the implementation rather than replace the analytical correctness of the proof. 
\subsection{Computational Efficiency}

After validating correctness, we benchmarked the two evaluators on larger
networks with
\[
n\in\{25,50,100,200,400\}.
\]
For each of the five tree families and each network size, three independently
seeded instances were generated. Twenty-five sampled two-link sets were evaluated on each instance, giving 1875 two-link evaluations in total. The benchmarks used the uniform model defined above---independent integer weights on $\{1,\ldots,10\}$ for non-root devices and weight zero for the root---and $\kappa=50$.

Both methods were applied to the same backup link sets. Exhaustive evaluation
computes full loss for all $n-1$ possible original-edge failures, whereas the
frontier method performs full covered-loss evaluation only at the frontier
edges and additionally considers the worst uncovered failure.

Table~\ref{tab:frontier-performance} shows that the number of failures
requiring evaluation under the exhaustive method grows directly with network
size, from 24 at $n=25$ to 399 at $n=400$. In contrast, the mean number of
failures scored by the frontier method remained close to five throughout the
benchmark. This frontier count includes the worst uncovered failure when one
exists, in addition to the covered frontier failures. Every row averages the
375 evaluated two-link sets at that network size.

Consequently, the reduction in full failure evaluations increased from
approximately $80.3\%$ at $n=25$ to $98.7\%$ at $n=400$. Aggregate runtime
speedup likewise increased with network size, from approximately
$2.07\times$ to $19.61\times$. For each network size, aggregate speedup is
the total exhaustive-evaluator runtime over all 375 sets divided by the total
frontier-evaluator runtime over those same sets. The reported count reduction
is one minus the mean frontier count divided by the exhaustive count $n-1$.

\begin{table}[t]
\centering
\caption{Mean failure counts and aggregate runtime speedup by network size.
The frontier mean includes one worst uncovered failure when present.}
\label{tab:frontier-performance}
\scriptsize
\begin{tabular}{@{}rcccc@{}}
\toprule
$n$ &
\shortstack{Mean exhaustive\\failures evaluated} &
\shortstack{Mean frontier\\failures evaluated} &
\shortstack{Mean count\\reduction} &
\shortstack{Aggregate runtime\\speedup} \\
\midrule
25  & 24  & 4.73 & 80.3\% & 2.07$\times$ \\
50  & 49  & 4.81 & 90.2\% & 3.58$\times$ \\
100 & 99  & 5.01 & 94.9\% & 6.58$\times$ \\
200 & 199 & 5.03 & 97.5\% & 11.50$\times$ \\
400 & 399 & 5.14 & 98.7\% & 19.61$\times$ \\
\bottomrule
\end{tabular}
\end{table}

Runtime speedup varied by topology because the cost of evaluating a failure depends on the size of its downstream component. Thus, the reduction in the number of evaluated failures provides a more topology-independent measure of the frontier method's structural improvement. 

All timing experiments were performed using Python 3.9.6 on an Apple Mac Mini (M1, 2020),
with both evaluators run on the same generated instances and backup-link sets.

\section{Engineering Interpretation}
The input data can be obtained from an installation map. Vertices represent
controllers, sensors, access points, or junction boxes; the root represents
the gateway. Criticality weights may encode device count, safety importance,
production value, or a weighted combination. Candidate links are generated from physically feasible conduit routes and other installation constraints.

A deployment workflow is straightforward: export the network tree,
assign or estimate weights, generate cable candidates, run the
algorithm, and inspect both the recommended link and the edges it protects. Possible applications
include warehouse sensors, agricultural monitoring, tunnel instrumentation,
temporary field networks, and daisy-chained robotic subsystems.

From an engineering-design perspective, the frontier result permits an exact resilience assessment without simulating the delay consequences of every protected cable failure. This is particularly useful when backup-link alternatives must be screened repeatedly during network design, because the number of full covered-failure evaluations remains bounded independently of network size for a fixed two-link design.


\section{Limitations and Future Work}
The current model assumes a single failure of an original tree edge,
perfect operation of installed backup links, static device weights,
fixed link latencies, and the installation of at most two backup links.
Rerouted traffic is restricted to paths using at most one installed
backup link.

An important extension is the selection of more than two backup links.
The branch-wise monotonicity argument extends naturally to more than two installed links, but higher-link analogues of Theorem $2$ that bound the number of consistently-covered segments and resulting frontier edges are more difficult to state. 

Interestingly, the largest frontier set observed in the dataset contained six edges, far less than the upper bound of $10$ established by Corollary $1$. Existence of an example that exhibits $10$ frontier edges is currently unknown to the authors; the tightness of this bound is thus open.

\section{Conclusion}
We formulated a delay-aware reinforcement problem for rooted tree networks using at most two backup links. The loss model distinguishes complete disconnection from additional latency caused by rerouting. 

The protected paths of two links can be decomposed into a constant number of consistently-covered segments. After splitting those segments into monotone branches, failure loss is non-decreasing toward the root. Consequently, the worst covered failure on each branch occurs at its topmost edge. 

This frontier property supports exact evaluation of a fixed backup link set without testing every covered edge failure. 
\section*{Acknowledgment}

The authors thank Prof. Guillermo Goldsztein of the Georgia Institute of
Technology for helpful guidance and feedback on this project. The authors acknowledge the usage of OpenAI's Chat GPT (GPT-5.6 Sol) on formatting and proofreading. All mathematical arguments, experimental methodology, and reported results were completed, reviewed, and verified by the authors. 
\balance

\end{document}